\documentclass[superscriptaddress,twocolumn,10pt]{revtex4-1}

\usepackage{amsmath,graphicx,color}
\usepackage{booktabs,array,dcolumn}

\usepackage{multirow}
\usepackage{times}
\usepackage{xcolor,soul}
\newcolumntype{C}{>{\centering}p}

\usepackage{hyperref}
\usepackage[acronym]{glossaries}
\newacronym{bcc}{BCC}{body-centred cubic}

\newacronym{eam}{EAM}{Embedded Atom Method}

\newacronym{fcc}{FCC}{face-centred cubic}

\newacronym{hcp}{HCP}{hexagonal close-packed}

\newacronym{mc}{MC}{Monte Carlo}
\newacronym{md}{MD}{molecular dynamics}
\newacronym{meam}{MEAM}{Modified Embedded Atom Method}
\newacronym{mlip}{MLIP}{machine-learned interatomic potential}

\newacronym{rdf}{RDF}{radial distribution function}

\newacronym{tehmc}{TE-HMC}{total energy Hamiltonian Monte Carlo}
\glsdisablehyper
 
\usepackage{float}

\begin{document}

\title{Sampling the melting point with nested sampling: insights into 
the transition and finite-size effects}

\author{Vincent G. Fletcher}
\email{Vincent.Fletcher@warwick.ac.uk}
\affiliation{Department of Physics, University of Warwick, Coventry, CV4 7AL, UK}

\author{Livia B. P\'artay}
\email{Livia.Bartok-Partay@warwick.ac.uk}
\affiliation{Department of Chemistry, University of Warwick, Coventry, CV4 7AL, UK}

\date{\today}

\begin{abstract}
We investigate the effect of system size and the $h_\mathrm{min}$ cell shape restriction parameter on the thermodynamic property predictions calculated from nested sampling.
By systematically studying the effects using a range of \gls{eam} potentials, we provide an assessment of the specific impact to the accuracy of nested sampling compared to large-scale \gls{md} simulations.
The analysis acts as guidance for parameter choices in nested sampling, particularly for studies sampling the isothermal-isobaric ($NPT$) ensemble.
\end{abstract}

\maketitle

\section{Introduction}

Enhanced sampling methods play an important role in atomistic modelling, enabling efficient exploration of complex configuration spaces. With the emergence of \glspl{mlip}, such approaches have become increasingly practical, offering a balance between computational cost and near \textit{ab initio} accuracy. However, the combined expense of both advanced potentials and truly unbiased sampling methods -- particularly across phase transitions -- often limits simulations to relatively small system sizes. 
Further emphasising the need for reliable and well-understood methodologies is the fact that many unbiased sampling approaches are currently used to generate training data for \glspl{mlip}.\cite{pickard_ephemeral_2022, salzbrenner_developments_2023, poul_automated_2025, kruglov_phase_2019, fletcher2025autonomous}

Nested sampling~\cite{bib:skilling,NS_all_review} is one such method that has seen growing application in atomistic simulations.\cite{unglert_replica_2025, fletcher2025autonomous, unglert2023neural, carbon_GAP_ns, zirconium_ns, NS_all_review, NS_mat_review, NS_lithium, dorrell_thermodynamics_2019, CuPt_ns, pt_phase_dias_ns, riccius2026finite, yang_surface_2024, chatbipho_adsorbate_2025}
Over the past decade, nested sampling has emerged as a powerful technique to sample the configuration space of atomistic systems, allowing the automatic generation of thermodynamically relevant configurations starting from the gas phase and progressing towards the ground state structure.\cite{1st_NS_paper,NS_mat_review}
Using unbiased sampling to determine the relative stability of a material's phases, without relying on any prior knowledge of the system, means nested sampling can also identify previously missed but thermodynamically relevant structures.\cite{jagla, jagla_2D, adesida2026revisiting, NS_lithium, CuAu_Pastewka, zirconium_ns, iron_ns}
These advantages of nested sampling have been exploited in validating \glspl{mlip}~\cite{AgPd_ML,kloppenburg2023general}, and used to extend or create thermodynamically informed training datasets.\cite{carbon_GAP_ns,unglert2023neural,fletcher2025autonomous}
However, depending on the complexity of the potential energy surface, a nested sampling run performed with $\approx 100$ atoms can require at least $10^8-10^{10}$ energy evaluations. 
Such a modest system-size already suffers from finite-size effects, but the still high computational cost of \glspl{mlip} often requires the system's size to be reduced further, even down to 20-30 atoms, to manage simulation cost and time.

Despite increasing applications and wider use, the sensitivity of nested sampling to some of the key algorithmic parameters, as well as their interplay with finite-size effects, remains insufficiently characterised.
Addressing this deficiency is critical for wider adoption of the method, as users must make an informed decision on choosing sampling parameters, to generate reliable thermodynamic information and to interpret the sampling results accurately.

In this work, we systematically study the effect of changing the number of atoms used in the sampling and investigate the effect of sampling different cell shapes.
We then provide an assessment of the effects on thermodynamic property predictions obtained within the nested sampling framework compared to large-scale \gls{md} simulations and free energy calculations.
We do this by exploring the configuration space of a range of \gls{eam}-type potentials, focussing on the liquid-solid transition, for metals where the thermodynamically stable solid phase is \gls{fcc}, \gls{hcp} or \gls{bcc}. 

These results and analysis should serve as a useful resource to help future atomistic nested sampling studies to choose specific sampling parameters and understand the effect of those choices on the thermodynamic property predictions.

In our discussion we concentrate on specific parameters, and suggest the reader to refer to Ref.~\cite{NS_all_review} for a general introduction and overview of the nested sampling method, and to Ref.~\cite{NS_mat_review} for a detailed description and review of the method in the materials modelling context.

\section{Computational details}

\begin{figure}[hbt]
\begin{center}
\includegraphics[width=\linewidth,angle=0]{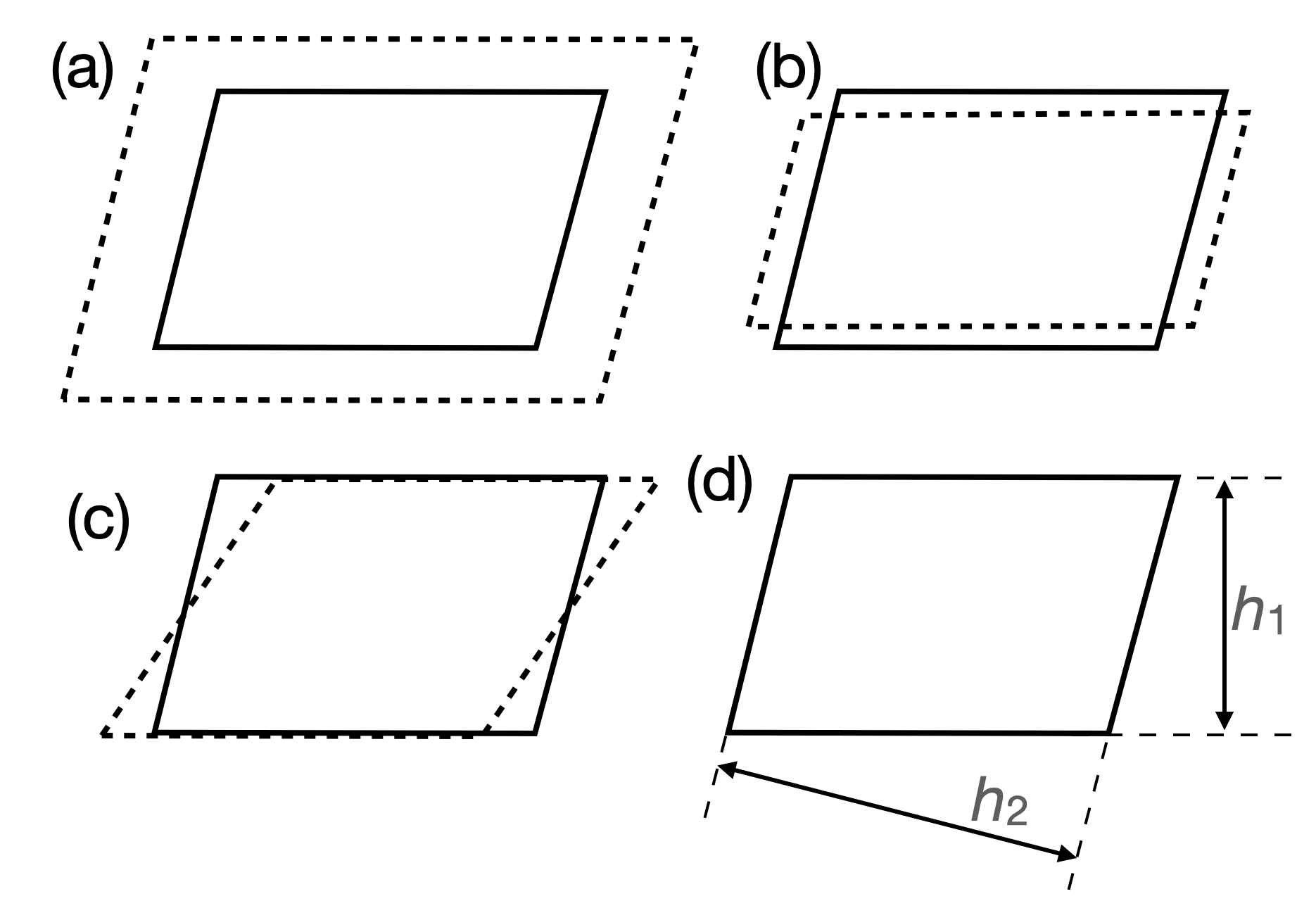}
\end{center}
\vspace{-20pt}
\caption{Schematic 2D representation of lattice moves used during decorrelation: (a) volume change, (b) stretch step and (c) shear move. Panel (d) shows the heights of a non-orthogonal cell.}  
\label{fig:lattice}
\end{figure}

Constant pressure nested sampling calculations were performed as presented in~\cite{pt_phase_dias_ns}, using the parallel implementation of the nested sampling algorithm in the {\tt pymatnest} python software package~\cite{pymatnest}, under 1~GPa of pressure. 
The number of walkers (determining the resolution of the sampling) was set to $1200$, with initial configurations generated randomly in a volume of $500~\mathrm{\AA}^3/\mathrm{atom}$. 
During the sampling, configurations were decorrelated by $1000$ ($2000$ in case of 108 atoms) \gls{tehmc} steps, using the LAMMPS package~\cite{LAMMPS} for the dynamics. 
In the case of sampling the isobaric ensemble, not only the volume but also the shape of the simulation cell needs to be varied to allow different crystalline structures to be accommodated. During the standard implementation of nested sampling for materials, this is achieved via volume-conserving stretch and shear moves, deforming the cell diagonally and off-diagonally respectively (see Figure~\ref{fig:lattice}(a)-(c)). 
However, it can be shown that highly anisotropic cells can dominate the sampling~\cite{frenkel2013} in the initial low density phases, where sampling self-interaction through the periodic boundaries leads to a potential energy minimum.
To avoid the sampling becoming trapped in such minima, a minimum cell height criterion is introduced, rejecting any cell step that would decrease the shortest cell height below a set threshold, $h_\mathrm{min}$~\cite{Rob_thesis,pt_phase_dias_ns}. 
Thus, the following criterion has to be satisfied at every point during the sampling:
$$ h_\mathrm{min} < \mathrm{min}\{h_1,h_2,h_3\}/V^{1/3},$$
where ${h_1,h_2,h_3}$ are the heights of the three-dimensional triclinic cell (see Fig.~\ref{fig:lattice}(d)) and $V$ is its volume. In this formalism $h_\mathrm{min}=1.0$ corresponds to cubic cells, and the lower the value the larger distortion is allowed.

In their thesis, Baldock presented a comparison of various $h_\mathrm{min}$ values and their effect on the melting and boiling transitions in case of a periodic Lennard-Jones system~\cite{Rob_thesis,NS_mat_review}. These suggested that for 64 particles $h_\mathrm{min} > 0.65$ has to be used to leave the melting transition unaffected and $h_\mathrm{min} > 0.35$ to maintain accuracy of the boiling temperature. 

However, our previous studies suggested that the optimal cell height restriction strongly depends on the size of the system and possibly on the symmetry of the thermodynamically stable crystalline phase as well. 
In order to explore these effects systematically, we performed a series of nested sampling runs, varying the $h_\mathrm{min}$ parameter between 0.5 and 1.0, repeating the simulations with 16, 32, 64 and 108 atoms (to avoid restricting our study to system sizes commensurate with $2^n$, we performed further simulations with 24 and 30 atoms using one of the potential models).
To compare the effect of different crystalline phases, we selected two \gls{fcc} metals, copper and aluminium (described by \gls{eam} models developed by Mishin \textit{et al.}~\cite{mishin2001Cu} and Mendelev \textit{et al.}~\cite{Al_mendelev2008}, respectively), the \gls{hcp} metal magnesium (\gls{eam} model by Wilson \textit{et al.} \cite{wilson_Mg_2016}) and \gls{bcc} iron (Chamati \textit{et al.} \cite{Chamati_potential}). 
With optimal $h_\mathrm{min}$ parameters we performed further nested sampling calculations to compare the finite-size effect across various models in predicting the melting temperature. These included another aluminium \gls{eam} by Zope \textit{et al.}~\cite{Al_zope2003}, another magnesium \gls{eam} by Zhou \textit{et al.}~\cite{Mg_Zhou}, a tungsten \gls{eam} by Marinica \textit{et al.}~\cite{marinica2013W}, and a nickel \gls{eam} by Mishin \textit{et al.}~\cite{mishin_nickel}.
All potential models were used via the LAMMPS compatible tabulated format, taken from the OpenKIM database\cite{tadmor_potential_2011}.

We also performed reference molecular dynamics simulations on the isobaric ensemble to calculate the average enthalpy of both the liquid and solid phases at a series of temperatures and at 1~GPa. These simulations were performed using LAMMPS~\cite{LAMMPS}, with 1372 and 1024 atoms for close-packed and \gls{bcc} solid phases, respectively, using the Nos\'{e}-Hoover thermostat and barostat, and collecting statistics during 200~ps long simulations.  

Reference melting temperatures of each potential was determined at 1~GPa with the automated melting temperature calculation of the {\tt calphy} package\cite{menon_automated_2021}, using 1372 and 1458 atoms for close-packed and \gls{bcc} solid phases, respectively. The Nos\'{e}-Hoover thermostat and barostat were used, performing $10,000$ equilibration and $15,000$ switching steps. Using these parameters the standard deviation of the melting temperature was found to be less than 10~K. 

\section{Results}
For small system sizes (less than a hundred atoms), finite-size effects are expected to influence the free energy of both the liquid and solid phases, and consequently the predicted phase transition temperature. 
To investigate the origin of these effects and identify simulation parameters that minimise them, we performed a systematic series of nested sampling simulations using different system sizes and cell-shape constraints. 
We first examined their effects on the enthalpy and the temperature weighted \glspl{rdf} to gain insight into the structural origins of the observed enthalpy differences.
We then looked at how the melting temperature predictions are effected by the system size and cell-shape constraints.
Finally, we used this data to comment on how the finite-size effect alone impacts melting temperature predictions calculated using nested sampling.

\subsection{Enthalpy Predictions}
\begin{figure}[h!]
\begin{center}
\includegraphics[width=\linewidth,angle=0]{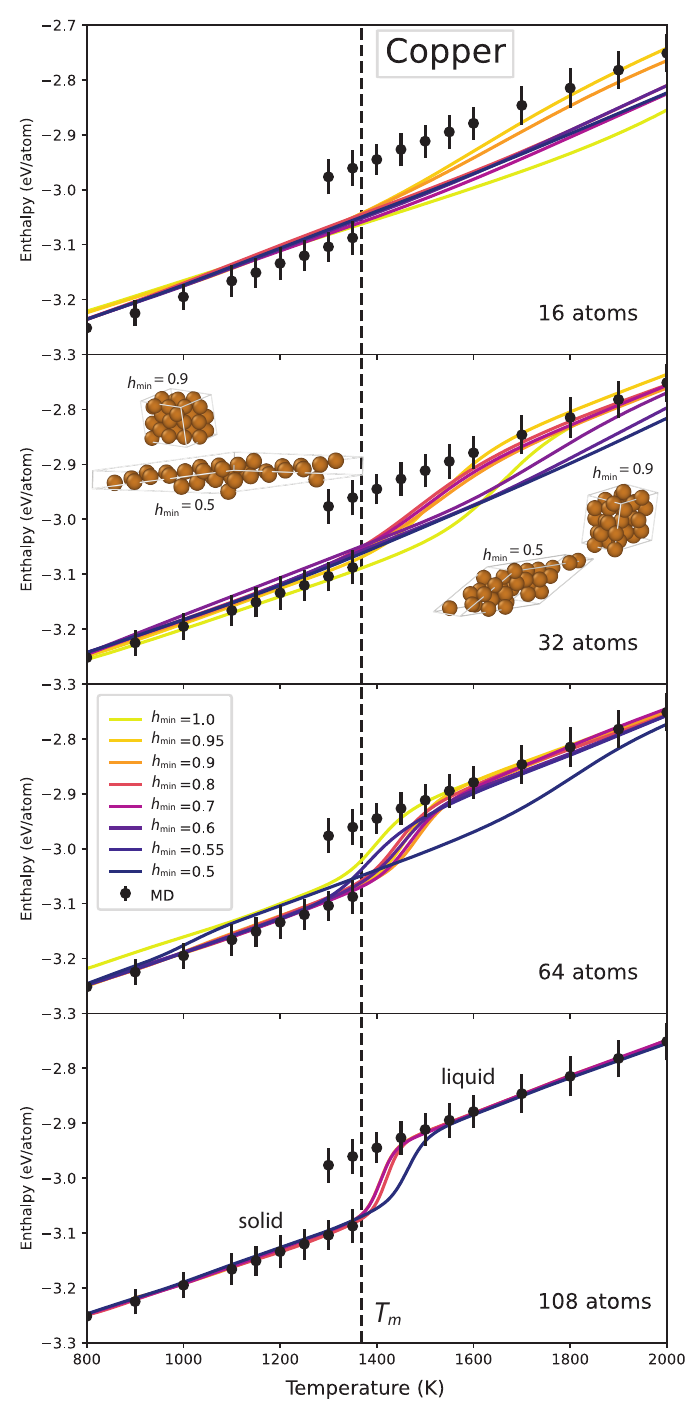}
\end{center}
\vspace{-20pt}
\caption{Enthalpy as a function of temperature for a copper EAM~\cite{mishin2001Cu}. Coloured lines correspond to nested sampling results using different system sizes with different $h_\mathrm{min}$ parameters (for 108 atoms only four $h_\mathrm{min}$ were used). Black symbols show the average enthalpy and its standard deviation calculated from large-scale MD simulations, and thus is the same across all panels. The vertical dashed line corresponds to the melting temperature of the model, $T_m = 1368~\mathrm{K}$ determined using {\tt calphy}. Example snapshots from the 32-atom nested sampling run are shown in the corresponding panel, with $h_\mathrm{min}$=0.9 and 0.5 both in the liquid and solid phases.}  
\label{fig:TH_copper}
\end{figure}

Using a copper \gls{eam}~\cite{mishin2001Cu} as a test case, we calculated the temperature dependent enthalpy curves for a series of nested sampling runs with different $h_\mathrm{min}$ values across different system sizes, and compared the results to those of large-scale $NPT$ \gls{md} simulations.
These results are shown in Figure~\ref{fig:TH_copper}.
We repeated these calculations for an iron \gls{eam}~\cite{Chamati_potential} and a magnesium \gls{eam}~\cite{wilson_Mg_2016}; the results can be found in the appendix.

The liquid-solid transition region is identified by a characteristic enthalpy drop (corresponding to the latent heat), which becomes sharper and shifts down closer to the reference value of $T_m=1368~\mathrm{K}$ (determined for this model by {\tt calphy}) as the size of the system increases. 
It is also apparent from the figure that the cell ratio restriction value has an outsized effect on the enthalpy predictions \textit{above} the reference transition temperature, with a more substantial influence on the smaller system sizes than the larger.

A perfectly cubic cell, enforced by using $h_\mathrm{min}=1.0$, restricts the configurations that can be accommodated so that, in this case, the thermodynamically most stable \gls{fcc} structure cannot be formed at all if using 16 or 64 atoms and only one symmetry can be sampled.
For these systems, allowing even just 5\% distortion improves behaviour significantly, better reproducing the enthalpy of both the liquid and solid phases around the transition.
There is then a range of $h_\mathrm{min}$ values that do not influence the predictions substantially, but this range is evidently system size dependent, with larger system sizes being less effected by the parameter choice.
For the 108 atom system, any $h_\mathrm{min}$ value of 0.55 or above provides results that agree with the large-scale \gls{md} predictions, but for the 32 atom system the $h_\mathrm{min}$ value must be 0.7 or above to get the best agreement.
Not surprisingly, reducing $h_\mathrm{min}$ further than these minimum acceptable values introduces serious deviations in the enthalpy curves.
This is because flattened cells allow self-interactions through the periodic boundaries, resulting in configurations that are crystalline in at least one direction.
These samples make it appear as though solid structures have a larger phase-space volume than the higher entropy fluid phase, overall causing the melting temperature to be overestimated. 

\subsection{Impact on Structure}
\begin{figure}[hbt]
\begin{center}
\includegraphics[width=\linewidth,angle=0]{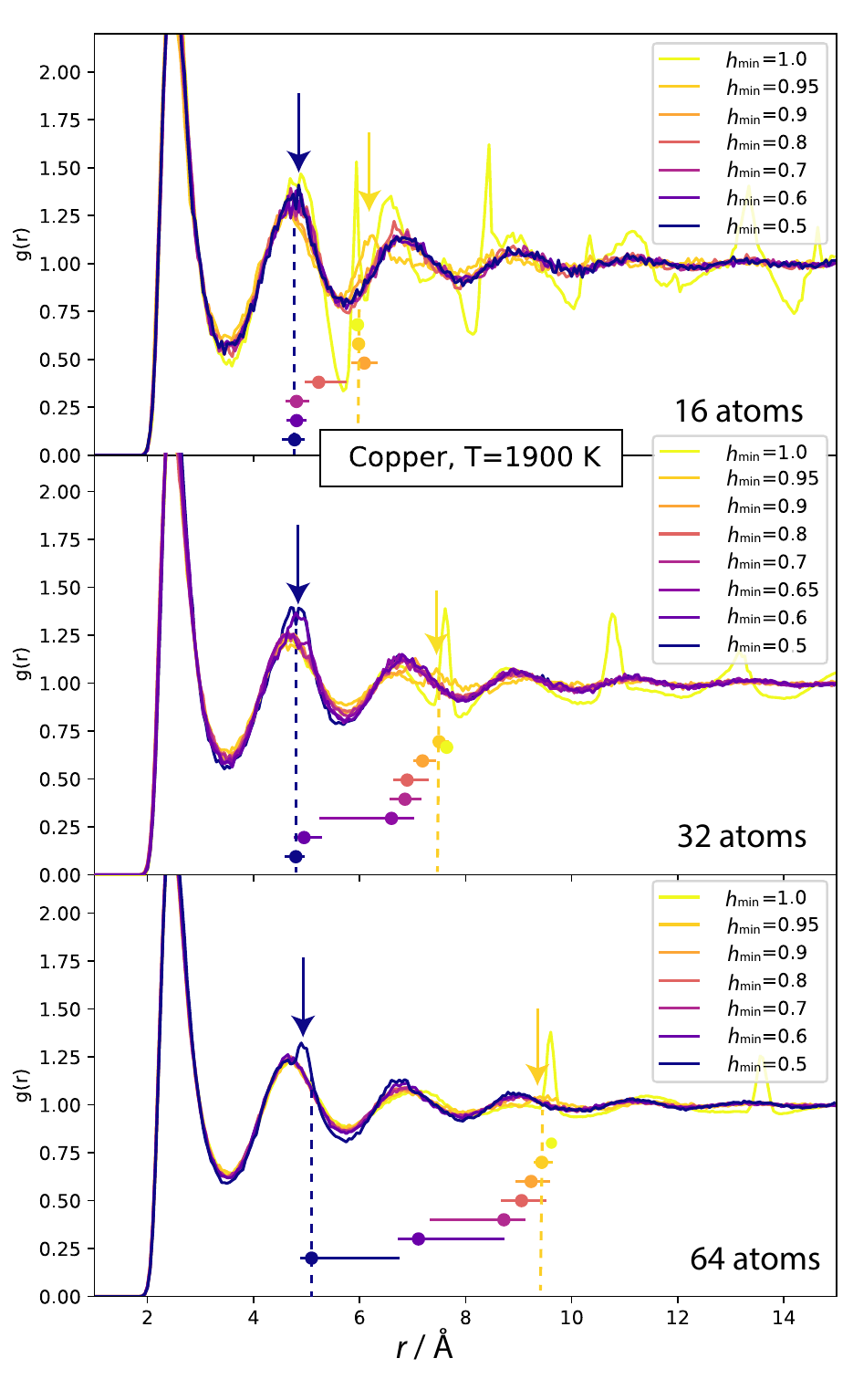}
\end{center}
\vspace{-20pt}
\caption{Temperature weighted RDFs of the liquid phase ($T=1900\mathrm{~K}$) for a Copper EAM\cite{mishin2001Cu}, calculated using three different system sizes with different $h_\mathrm{min}$ restrictions. Colours indicate the $h_\mathrm{min}$ restrictions applied during the run. Coloured arrows highlight the features causing deviations for $h_\mathrm{min}=0.5$ and $h_\mathrm{min}=0.95$. Coloured symbols and vertical bars show the median minimum periodic distance and the corresponding 20-80 percentile range, calculated for configurations corresponding to temperature range $1900\pm50\mathrm{~K}$.}  
\label{fig:rdf_copper}
\end{figure}

To provide insight into the structural origin of the enthalpy finite-size effects, we calculated the \glspl{rdf} of configurations generated during nested sampling, and calculated their phase space volume-weighted average, to get thermodynamically representative \glspl{rdf} at different temperatures. Figure~\ref{fig:rdf_copper} shows the temperature weighted \glspl{rdf} at 1900~K (corresponding to the liquid phase, around 500~K above the melting point) calculated from the nested sampling copper simulations, varying system size and the minimum cell height restriction.
In addition to the \glspl{rdf}, we also provide the shortest cell length (after a Minkowski reduction) for the samples predicted to form between $1850-1950$~K.

When $h_\mathrm{min}=1.0$, and only cubic cells are allowed, the \gls{rdf} exhibits a sharp peak at the distance corresponding to the edge of the simulation box -- a periodicity arising due to the fixed cell shape for every sampled volume. 
Naturally, with smaller systems this periodicity occurs with greater frequency -- reflected by an increase in the number of sharp crystal-like peaks in the \glspl{rdf} with a decreasing number of atoms -- resulting in a greater impact on smaller systems.

Relaxing the $h_\mathrm{min}$ restriction allows different cell shapes to form, which quickly diminishes this artifact.
For any finite sized structure, certain peaks in the \gls{rdf} will align with the cell vector lengths, independent of the peaks created by neighbour shells.
Relaxing the restriction allows the cell vectors to better align with the neighbour shells, as seen in Figure~\ref{fig:rdf_copper}; when the restriction is decreased from 1.0, the distribution of the shortest length of the sampled cells moves to aligns with a peak created by a neighbour shell on the \gls{rdf}.
However, when the restriction is further reduced so that the shortest sampled cell lengths can align with multiple neighbour shells -- such as 64 atoms with $h_\mathrm{min}=0.5$ or 32 atoms with $h_\mathrm{min}=0.6$ -- the larger cell lengths are no longer sampled, showing a clear preference for cells that are flatter and thus have greater periodicity.

This causes noticeable differences to the \glspl{rdf} where there are increases to the heights of the nearer neighbour peaks, as seen clearly in 32 atoms with $h_\mathrm{min}=0.5$ or $h_\mathrm{min}=0.6$, but also less clearly in 16 atoms with $h_\mathrm{min}\leq 0.7$.

A poor $h_\mathrm{min}$ choice can also lead to a critical issue if the shortest cell length cannot align exactly with the closer neighbour shell.
This results in an anomalous peak near the closer neighbour shell, for example as seen in the case of the 64 atom sampling with $h_\mathrm{min}=0.5$.
This is also seen more subtly in the 32 atom $h_\mathrm{min}=0.65$ and 16 atom $h_\mathrm{min}=0.8$ cases, where additional peaks can be seen on close inspection.
This effect is worst when the equilibrium peak is sharp, so it has the greatest impact when the sampled cell lengths try to align with nearer neighbour shells.

Predictably, the range of values for the different system sizes where the expected liquid-like \glspl{rdf} are observed, coincides with the parameter sets that best aligned with the large scale \gls{md} simulations in Figure~\ref{fig:TH_copper}.

We also see that increasing system size or increasing the $h_\mathrm{min}$ restriction have the same effect of restricting the minimum sampled cell lengths to align with further distance neighbour shells.

These observations help define a lower bound for choosing the $h_\mathrm{min}$ restriction. 
While the precise threshold varies with system size, the underlying mechanism remains the same: the onset of erroneous behaviour is dictated by the same characteristic length scale, where sampled cell lengths do not coincide with the furthest distance neighbour shell.

\subsection{Material}
\begin{figure}[h!]
\begin{center}
\includegraphics[width=\linewidth,angle=0]{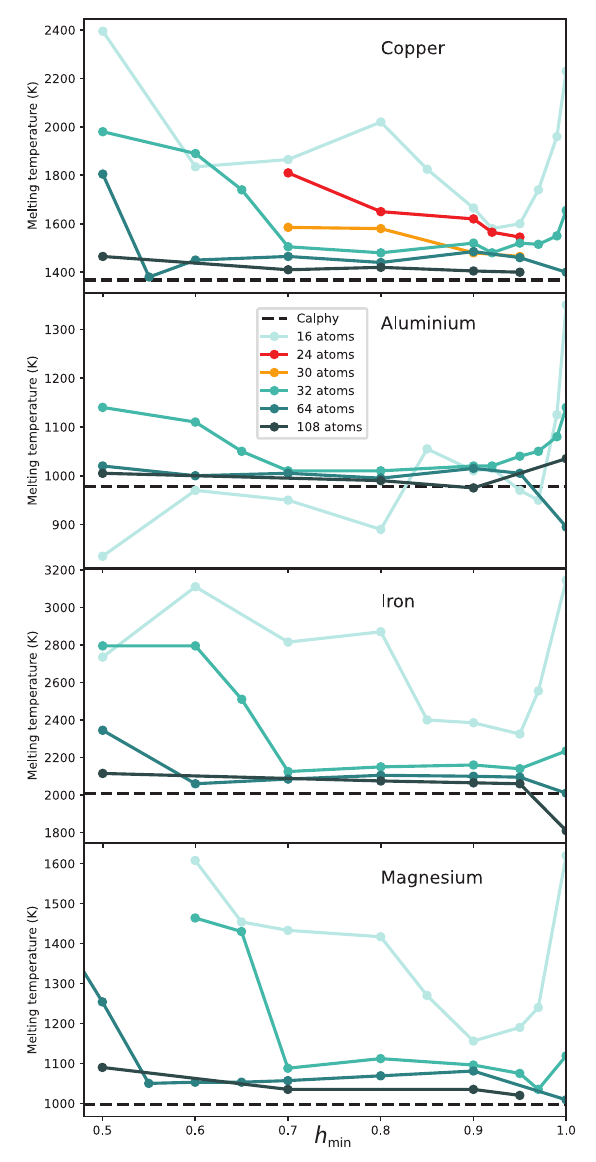}
\end{center}
\vspace{-20pt}
\caption{Predicted melting temperature as a function of the $h_\mathrm{min}$ restriction for different system sizes and different models (copper\cite{mishin2001Cu}, aluminium\cite{Al_mendelev2008}, iron\cite{Chamati_potential}, and magnesium\cite{wilson_Mg_2016}). All runs were done at 1~GPa pressure and with nested sampling parameters $K=1200$ and $L=1000$, except for 108 atoms, where the walk-length was increased to $L=2000$.} 
\label{fig:minh_cp_all}
\end{figure}

To understand how the predicted melting temperature depends on the choice of the $h_\mathrm{min}$ parameter at different system sizes, and whether this effect depends on the crystal structure, we performed additional simulations across different system sizes and cell restrictions for three further model potentials: another \gls{fcc} metal (aluminium \gls{eam}\cite{Al_mendelev2008}), a \gls{bcc} metal (iron \gls{eam}\cite{Chamati_potential}), and a \gls{hcp} metal (magnesium \gls{eam}\cite{wilson_Mg_2016}).
The nested sampling calculations confirmed that these models all form the expected crystalline phases upon freezing. 
In each nested sampling calculation, the melting temperature was determined by the location of the heat capacity peak. 
A systematic comparison is summarised in Figure~\ref{fig:minh_cp_all} for all four systems, comparing them to the melting temperatures obtained from {\tt calphy}. 

The results again indicate that nested sampling generally overestimates the melting temperature, with the degree of overestimation depending on both the system size and the choice of $h_\mathrm{min}$, aligning with what we saw in the case of the copper model.

As discussed in the previous section, enforcing a close to cubic cell can prevent the formation of the stable crystalline structure and we can calculate the exact maximum $h_\mathrm{min}$ values for a given crystal structure whereby increasing the restriction further would prevent the relaxed structure forming.
This is done by enumerating over all possible supercells with a fixed number of atoms and performing a Minkowski reduction on the cell vectors.
We provide these values for the relevant key crystal structures in Table~\ref{tab:hmin_ref}.

\begin{table}
\centering
\caption{Values of $h_\mathrm{min}$, for different structures and supercell sizes, above which the relaxed crystal cannot form. These values were calculated by enumerating over all possible supercells for the primitive unit cells.}
\begin{ruledtabular}
\begin{tabular}{ cccccc }
&&& HCP & HCP & HCP \\
\multirow{-2}{*}{Atoms} & \multirow{-2}{*}{FCC} & \multirow{-2}{*}{BCC} & $c/a$=1.533 & $c/a$=1.633 & $c/a$=1.733 \\
\hline
16  & 0.89 & 1.00 & 0.90 & 0.89 & 0.87 \\
24  & 0.95 & 0.95 & 0.99 & 0.99 & 0.99 \\
30  & 0.92 & 0.95 & 0.87 & 0.86 & 0.88 \\
32  & 1.00 & 0.94 & 0.94 & 0.92 & 0.90 \\
64  & 0.97 & 0.93 & 0.96 & 0.95 & 0.96 \\
108 & 1.00 & 0.98 & 0.97 & 0.96 & 0.95 \\
\end{tabular}
\end{ruledtabular}
\label{tab:hmin_ref}
\end{table}

Figure~\ref{fig:minh_cp_all} shows that all tested systems share a range of $h_\mathrm{min}$ values, typically between 0.9 and 0.95, where the predicted melting temperatures align consistently and closest with the reference value.
Table~\ref{tab:hmin_ref} shows that these are close to the largest $h_\mathrm{min}$ values that allow the relaxed ground state crystal structure to form while minimising the flattening of the cell.
Within this range, predictions across system sizes agree to within 200~K.
Below this $h_\mathrm{min}$ range, the melting temperature prediction of 16-atom simulations start to deviate rapidly, while 32-atom systems yield consistent predictions down to $h_\mathrm{min} = 0.7$, beyond which the melting temperature suddenly increases to the same higher (and incorrect) value as in case of the 16-atom system, due to the change to second-neighbour periodic interactions. 
As expected, larger system sizes are less sensitive to cell distortions, and thus the 64-atom system remains reliable down to $h_\mathrm{min} = 0.55$, whereas the 108-atom system appears unaffected even at $h_\mathrm{min} = 0.5$.

These results support that the observed trends and conclusions drawn from the copper data are transferable across multiple materials and models.

\subsection{Finite-Size Effects}
\begin{figure}[h!]
\begin{center}
\includegraphics[width=\linewidth,angle=0]{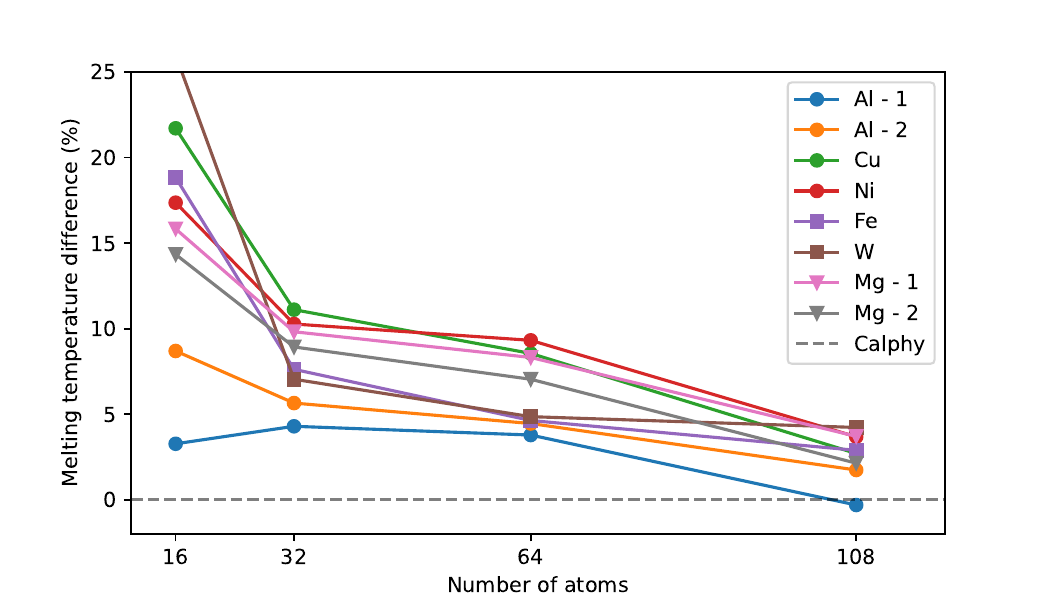}
\end{center}
\vspace{-20pt}
\caption{The percentage difference between melting temperatures predicted by nested sampling with different system sizes and the {\tt calphy} reference value. All runs were done at 1~GPa pressure and with nested sampling parameters $h_\mathrm{min}=0.9$, $K=1200$ and $L=1000$, except for 108 atoms, where the walk-length was increased to $L=2000$. Included models are Al - 1~\cite{Al_mendelev2008}, Al - 2~\cite{Al_zope2003}, Cu~\cite{mishin2001Cu}, Ni~\cite{mishin_nickel}, Fe~\cite{Chamati_potential}, W~\cite{marinica2013W}, Mg - 1~\cite{wilson_Mg_2016}, Mg - 2~\cite{Mg_Zhou}.}  
\label{fig:finite-size-effect}
\end{figure}

The collection of previous calculations allow us to provide an indication of the level of error caused by the system-size alone.
The previous sections showed that assessing the effect of finite-size on predicting the solid-liquid phase transition temperature by nested sampling should be done at an optimal $h_\mathrm{min}$ value, where the conclusions are least influenced by artefacts of the cell-shape.
To pick the largest acceptable value for all system sizes and structures, we used the data in Table~\ref{tab:hmin_ref} and Figure~\ref{fig:minh_cp_all} and fixed $h_\mathrm{min}$ at a value of 0.9.
Additionally, we performed sampling simulations with three further empirical potentials to understand how the finite-size effect depends on the choice of model.
The percentage deviation from the {\tt calphy} reference value are shown as a function of system size in Figure~\ref{fig:finite-size-effect}.

Although with 16 atoms equilibrium \gls{fcc} and \gls{hcp} phases cannot form with $h_\mathrm{min}=0.9$, generally the melting temperature is overestimated by around 15-23\%.
For 32 atoms and above, all equilibrium solid structures can form and Figure~\ref{fig:finite-size-effect} shows that the error drops to between 5-13\%.
With 64 atoms this error further decreases to between 5-10\%.
Finally with 108 atoms the error reduces to less than 5\% of large-scale free energy calculations.
The trends and magnitude of the errors are consistent across models, systems sizes, and crystal structures.
This data shows an overall consistent, systematic, and predictable error based on system size compared to large-scale \gls{md} simulations, which gives a rough guide for the level of inaccuracy that can be expected by nested sampling based on just system size.

\section{Conclusion}
In this work we assessed the effects of the system size and the minimum cell height restriction on predicting macroscopic thermodynamic properties using nested sampling.
We found that small $h_\mathrm{min}$ restriction values primarily effect the thermodynamic properties of the liquid phase, allowing sampling of crystalline-like structures that results in an underestimation of the phase space volume of the high-entropy phase, increasing the predicted melting temperature.
Conversely, we found that large $h_\mathrm{min}$ restriction values can prevent the equilibrium solid phase from forming, moreover, periodicity enforced by close to cubic cells can result in incorrect description of the liquid phase as well, particularly for the smallest systems. 

We looked at these effects across system size and found increasing the number of atoms and increasing the $h_\mathrm{min}$ restriction value have the same effect of decreasing periodicity and pushing the smallest sampled cell lengths to further distance neighbour shells.
Overall, we concluded the optimal $h_\mathrm{min}$ restriction value is the largest value that allows the sampled cell vectors to freely align with the furthest distance neighbour shell.
A $h_\mathrm{min}$ restriction value close to 0.9 satisfies this in most cases and gave the best melting temperature predictions across materials and system sizes. 
We used these results to provide a general guide for the difference in nested sampling predicted melting temperatures compared to free energy calculations caused purely by the finite-size effect: 16-atom nested sampling runs overestimate melting temperature by 15-23\%, while 108-atom calculations overestimate it by less than 5\%.

\begin{acknowledgements}

V.G.F. acknowledges funding from a studentship jointly by ICASE and AWE-Nuclear Security Technologies, and training support by the EPSRC Centre for Doctoral Training in Modelling of Heterogeneous Systems (EP/S022848/1).
L.B.P. acknowledges support from the EPSRC through the individual Early Career Fellowship (EP/T000163/1).
Computing facilities were provided by the Scientific Computing Research Technology Platform of the University of Warwick. 

\end{acknowledgements}

\bibliographystyle{naturemag}
\bibliography{main}

\appendix
\section{Enthalpy Predictions}
\begin{figure}[h!]
\begin{center}
\includegraphics[width=\linewidth,angle=0]{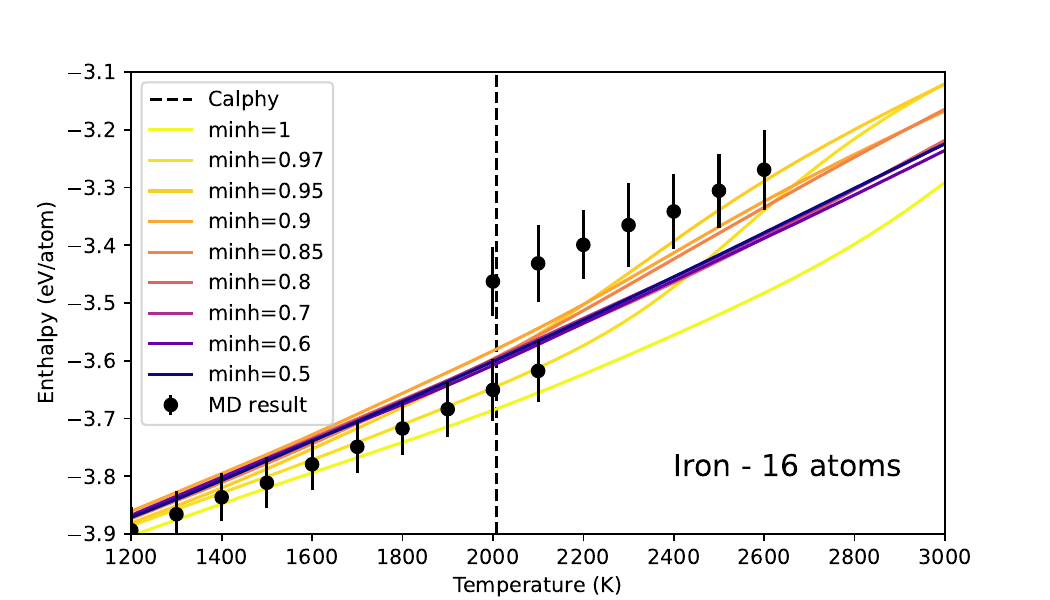}
\includegraphics[width=\linewidth,angle=0]{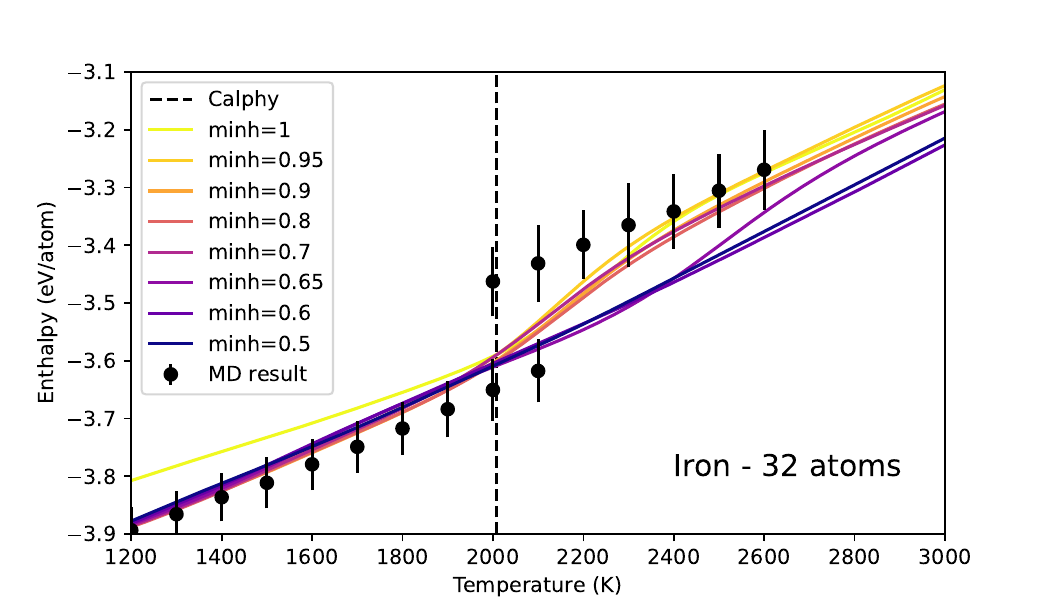}
\includegraphics[width=\linewidth,angle=0]{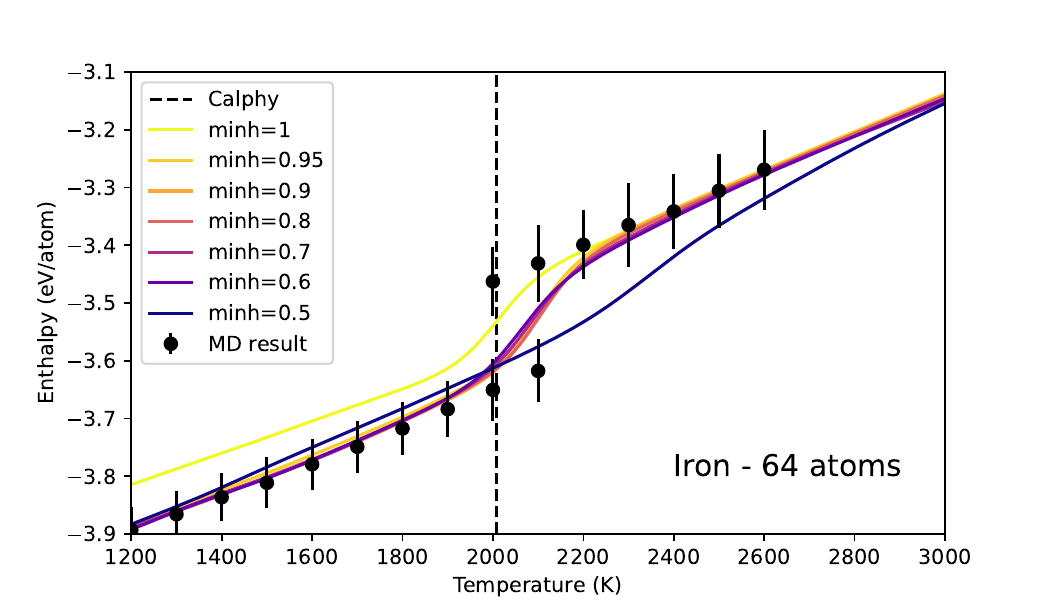}
\includegraphics[width=\linewidth,angle=0]{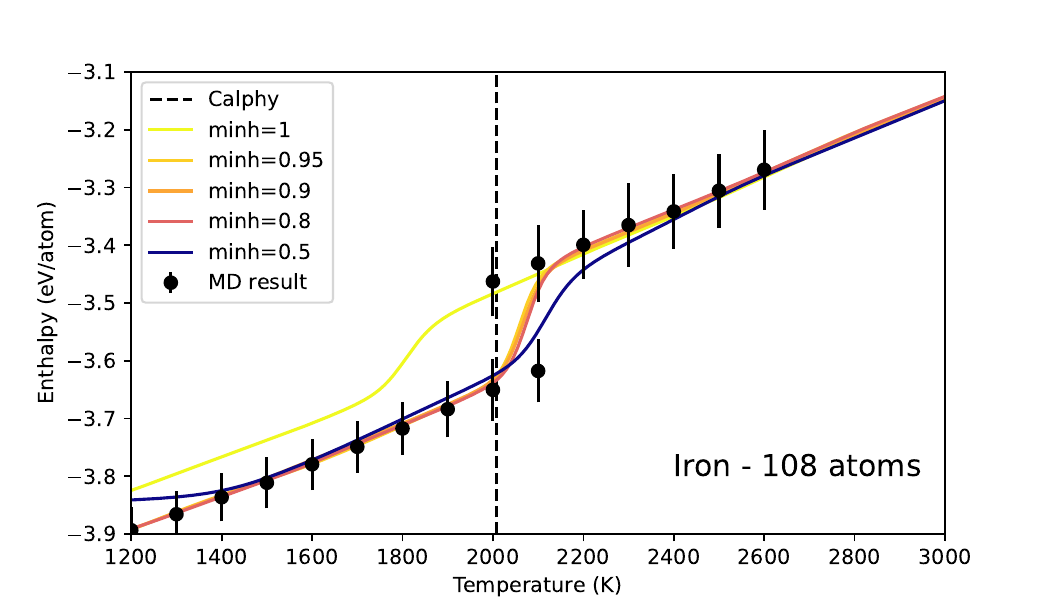}
\end{center}
\vspace{-20pt}
\caption{Enthalpy as a function of temperature for an iron EAM~\cite{Chamati_potential}. Coloured lines correspond to nested sampling results using different system sizes with different $h_\mathrm{min}$ parameters. Black symbols show the average enthalpy and its standard deviation calculated from large-scale MD simulations, and thus is the same across all panels. The vertical dashed line corresponds to the melting temperature of the model, $T_m = 2007~\mathrm{K}$ determined using {\tt calphy}.}  
\label{fig:TH_iron}
\end{figure}

\begin{figure}[h!]
\begin{center}
\includegraphics[width=\linewidth,angle=0]{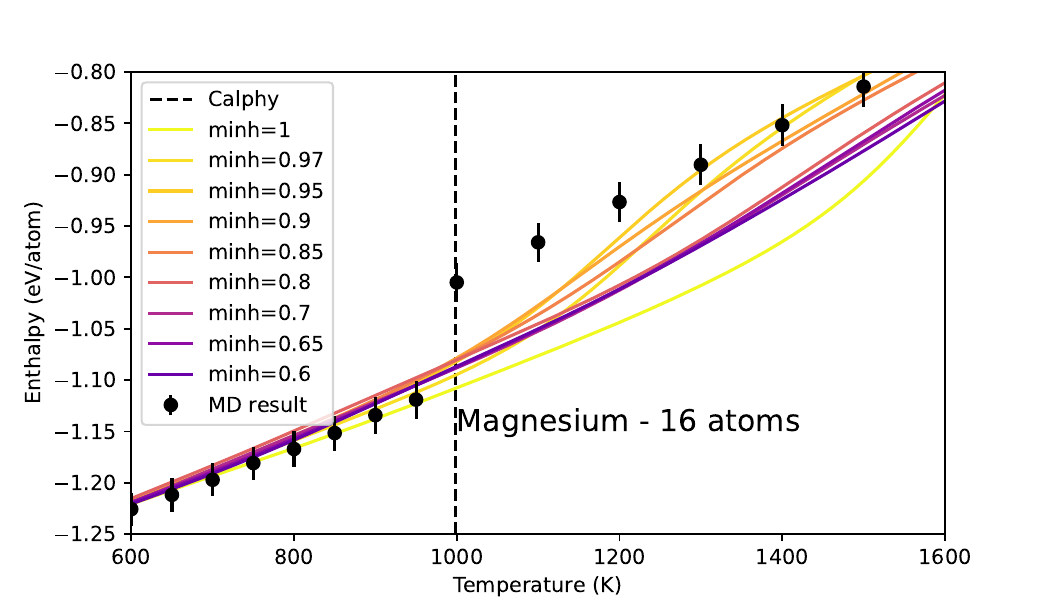}
\includegraphics[width=\linewidth,angle=0]{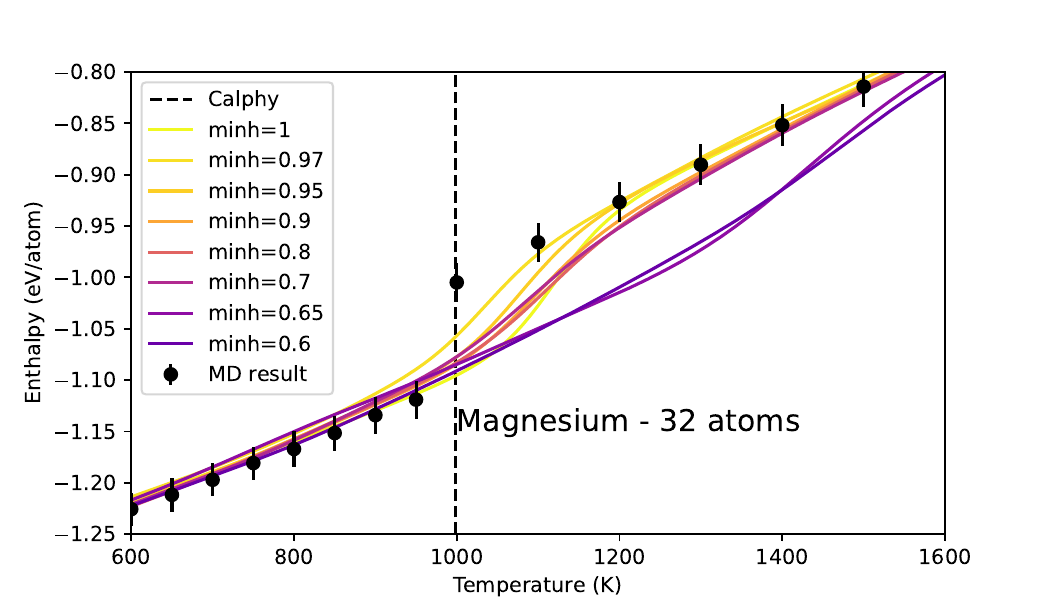}
\includegraphics[width=\linewidth,angle=0]{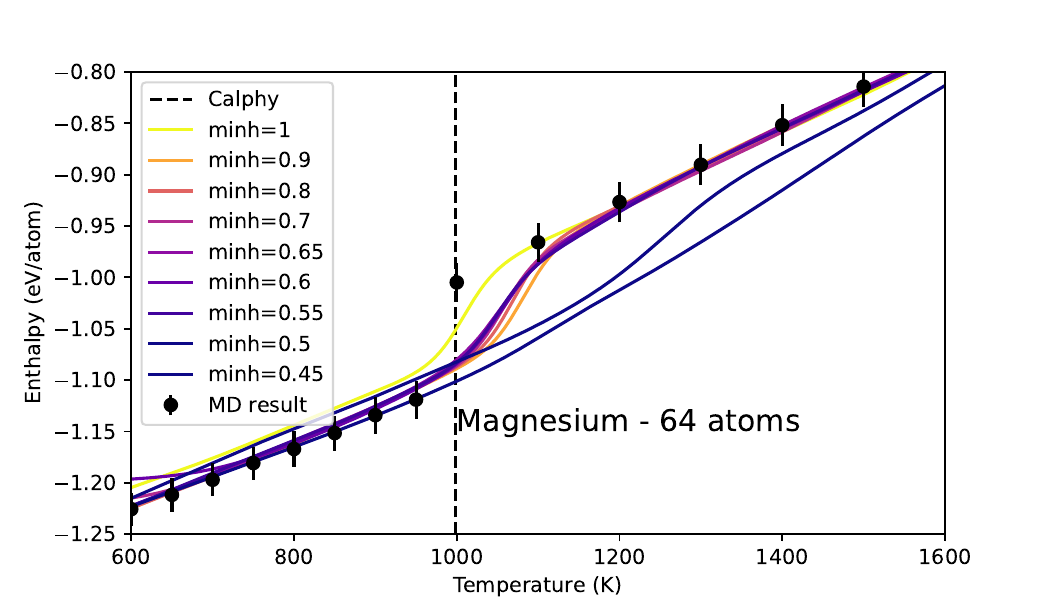}
\end{center}
\vspace{-20pt}
\caption{Enthalpy as a function of temperature for a magnesium EAM~\cite{wilson_Mg_2016}. Coloured lines correspond to nested sampling results using different system sizes with different $h_\mathrm{min}$ parameters. Black symbols show the average enthalpy and its standard deviation calculated from large-scale MD simulations, and thus is the same across all panels. The vertical dashed line corresponds to the melting temperature of the model, $T_m = 998~\mathrm{K}$ determined using {\tt calphy}.}  
\label{fig:TH_magnesium}
\end{figure}

In addition to the results presented in the first section of the main paper for copper, we repeated the calculations for two further systems, using an \gls{eam} model for iron\cite{Chamati_potential}, shown in Figure~\ref{fig:TH_iron}, and an \gls{eam} model for magnesium\cite{wilson_Mg_2016}, shown in Figure~\ref{fig:TH_magnesium}.
Using these models we calculated the enthalpy as a function of temperature for a series of nested sampling runs with different $h_\mathrm{min}$ values across different system sizes and compared the results to those of large-scale $NPT$ \gls{md} simulations.

\section{How long does it take to go through the freezing transition?}
\begin{figure}[h!]
\begin{center}
\includegraphics[width=\linewidth,angle=90]{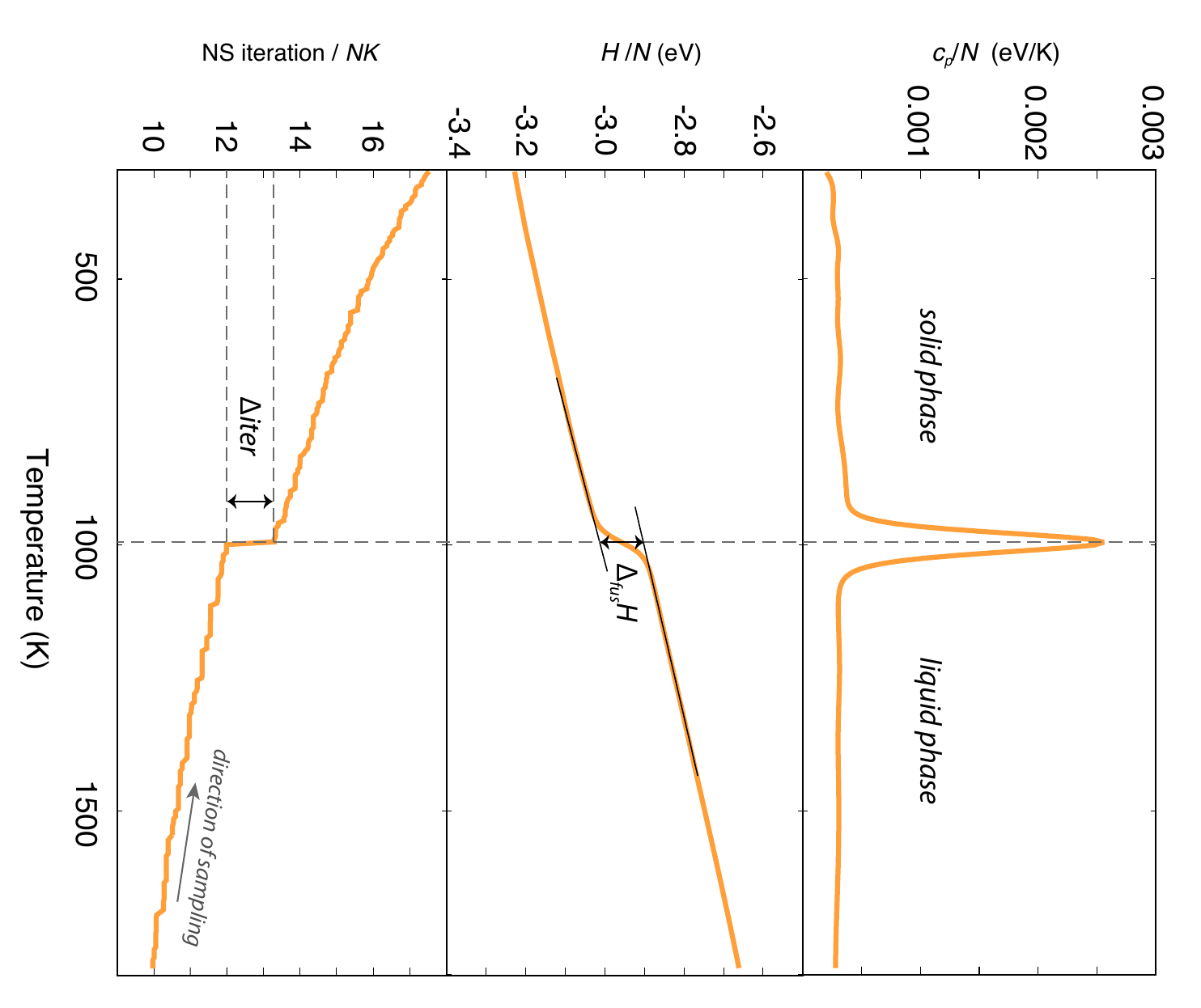}
\end{center}
\vspace{-20pt}
\caption{Results of a nested sampling run performed using 64 Al particles at 1~GPa pressure. Top panel shows the heat capacity curve, with a vertical dashed line highlighting the transition temperature corresponding to the peak. Middle panel shows the enthalpy, the lines fitted to the liquid and solid sections in order to determine the enthalpy change of the fusion ($\Delta_{fus} H$, marked by the arrow). Bottom panel demonstrates the progression of nested sampling, as the number of iteration (per particle and per walker) to sample energy levels corresponding to a given temperature. The size of the vertical section is the number of iterations spent sampling the transition.} 
\label{fig:Al_iter_demo}
\end{figure}

Nested sampling is an iterative top-down approach, using a set of uniformly distributed configurations called \emph{walkers} to sample the configuration space from the high-energy region towards the global minimum. 
At each nested sampling iteration, a sequence of \gls{mc} moves ensure that the distribution of the samples can be assumed to be uniformly distributed below the current energy level. 
The cost of the sampling is thus determined principally by the total number of nested sampling iterations and the number of \gls{mc} moves performed at each iteration.
For 64 atoms of aluminium at 1~GPa of pressure, Figure~\ref{fig:Al_iter_demo} shows approximately 16-20 nested sampling iterations are required per walker per atom, to reach the low-temperature solid structure starting from high energy gas-like configurations. 

The number of iterations required to converge properties down to a given temperature is different for every material, but of particular interest is how many iterations it takes to sample through phase transitions specifically; our experience has shown that different materials can take significantly longer than others.
To investigate this phenomena we looked at how this is related to the entropy change at the phase transition.

Since at the transition point the two phases are in equilibrium, in the $NPT$ ensemble their Gibbs free energy is identical. 
From this, the entropy change of the transition can be easily determined once the transition temperature and latent heat is known:
$$\frac{\Delta_f H}{T}  = \Delta_f S$$
Figure~\ref{fig:Al_iter_demo} demonstrates how $\Delta_f H$ and $T$ can be determined from nested sampling. 

\begin{figure}[h!]
\begin{center}
\includegraphics[width=\linewidth]{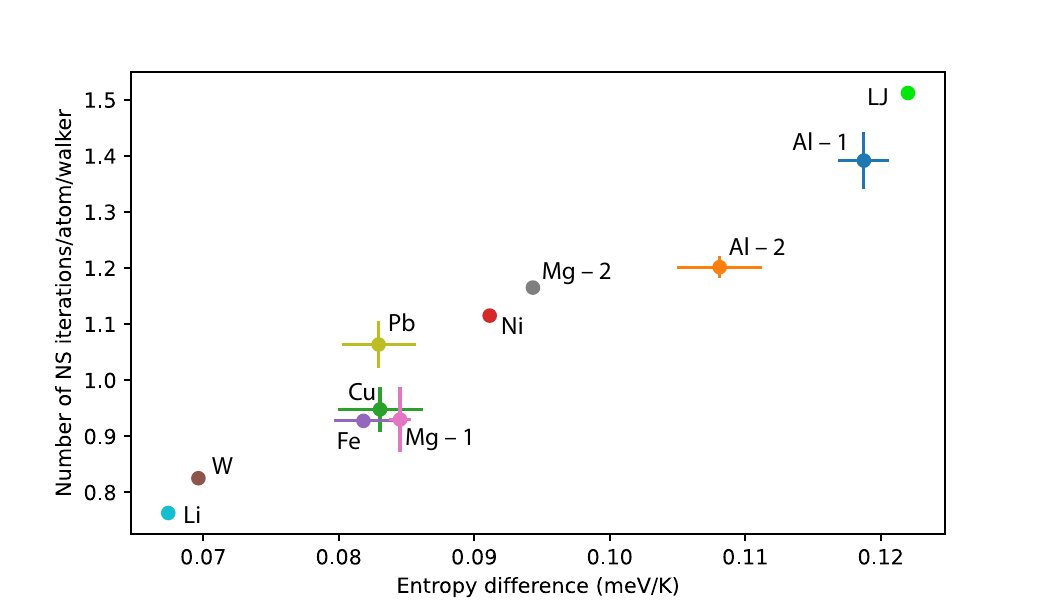}
\end{center}
\vspace{-20pt}
\caption{Number of nested sampling iterations required to sample across the liquid-solid transition, as a function of the entropy difference between the two phases at the transition, using the following models: 
Al - 1~\cite{Al_mendelev2008}, Al - 2~\cite{Al_zope2003}, Cu~\cite{mishin2001Cu}, Ni~\cite{mishin_nickel}, Fe~\cite{Chamati_potential}, W~\cite{marinica2013W}, Mg - 1~\cite{wilson_Mg_2016}, Mg - 2~\cite{Mg_Zhou}, Pb~\cite{wang_improved_2018}, Li~\cite{Lipot_Ackland} and the Lennard-Jones model. All results are for 108 atoms. Error bars show the standard deviation where multiple parallel runs were available. Lennard-Jones results are from\cite{NS_mat_review}.}  
\label{fig:delta_S}
\end{figure}

Plotting the results in Figure~\ref{fig:delta_S} shows a generally linear trend.
This trend is expected since a linear increase in entropy results from an exponential increase in the partition function, and nested sampling reduces phase space volume by a constant factor (or by a constant amount of entropy).
This is true throughout the sampling as well as at phase transitions.

\end{document}